\documentclass[aps,prl,twocolumn,superscriptaddress,floatfix]{revtex4-2}

\usepackage{graphicx}
\usepackage{amsmath,amssymb}
\usepackage{bm}
\usepackage[colorlinks=true,linkcolor=blue,citecolor=blue,urlcolor=blue]{hyperref}

\graphicspath{{figures/}}

\newcommand{\bcvo}{BaCu$_2$V$_2$O$_8$}
\newcommand{\nth}{n_{\mathrm{th}}}
\newcommand{\Rea}{\mathrm{Re}\,}
\newcommand{\ket}[1]{|#1\rangle}
\newcommand{\Smat}{\mathcal{S}}

\begin{document}

\title{Less light sends entanglement farther in a quantum magnet}

\author{J. Vahedi}
\email[]{javahedi@gmail.com}
\affiliation{Department of Physics and Earth Sciences and
Department of Computer Science, Constructor University, 28759 Bremen, Germany}

\date{\today}

\begin{abstract}
A light pulse can create pairs of triplons that fly apart and entangle distant sites of a quantum magnet. We show that a weaker pulse carries this entanglement farther. In a dimer chain, unpaired triplons and collisions destroy it at high density. The loss follows from exact two-triplon scattering and, to lowest order, is the same for all weakly coupled chains. For \bcvo, the effect survives up to about 100~K, and time-resolved x-ray scattering with 25~fs resolution could detect it.
\end{abstract}

\maketitle

\textit{Introduction.---}Entanglement in a many-body system out of equilibrium is carried by pairs of quasiparticles that are created together and move apart~\cite{Calabrese2005}. This picture explains the light-cone spreading of correlations and entanglement seen in cold atoms and trapped ions~\cite{Cheneau2012,Jurcevic2014}. Those experiments use artificial systems with single-site control or detection. In a solid, entanglement between distant spins has been inferred at equilibrium, below about 2~K~\cite{Sahling2015}. To launch it, the natural tool is a light pulse, and the natural question is how the pulse should be chosen to send entanglement as far as possible.

The obvious answer is to use more light, because more light makes more pairs. Here we show that this answer is wrong for a gapped quantum magnet. Entanglement between two distant dimers first grows with the pulse strength, then falls, and then vanishes, although the number of excitations keeps growing. The best pulse is weak, and the farther the target, the weaker it must be.

Dimerized magnets are well suited to this question. Their ground state is close to a product of singlets, and their excitations, triplons, are well-defined particles~\cite{Sachdev1990}. Neutron scattering has determined the couplings of several such materials, among them the alternating chain \bcvo~\cite{Klyushina2016,Klyushina2018}. Terahertz and phonon driving of dimerized magnets is under active study~\cite{Demazure2025,Yarmohammadi2021,Giorgianni2023}, but with a focus on energy flow, steady states and spectra. The entanglement carried by the pairs in real space has not been addressed, to our knowledge. For ordered antiferromagnets, light-driven entanglement has been studied between sublattices or halves of the system~\cite{Fabiani2022}, and time-resolved x-ray scattering has been proposed as an entanglement witness for driven electron systems~\cite{Hales2023}. There, a stronger pump raises the witness at a fixed momentum. Between two dimers at a fixed distance we find the opposite at strong driving.

Parametric driving also creates entangled pairs of quasiparticles in atomic condensates~\cite{Busch2014,Gondret2025}, and simulations show that collisions destroy this entanglement as the pairs multiply~\cite{Robertson2018}. In photon-pair sources, too, the best pair rate can fall as the channel gets worse~\cite{Holloway2013}. How the density of pairs limits the distance of entanglement in a magnet has not been studied, to our knowledge.

Our main results are the following. (i)~A pulse sets a finite range for the entanglement, and this range shrinks as the triplon density $n$ grows. (ii)~Two effects set the range: unpaired triplons, which we call strangers, outnumber the pair amplitude, and collisions destroy the pairs. (iii)~The collision loss follows from the exact scattering of two triplons and does not depend on the inter-dimer coupling to lowest order. (iv)~The effect survives realistic temperature and damping, and x rays can read it out without full state tomography.

\begin{figure}[t]
\includegraphics[width=\columnwidth]{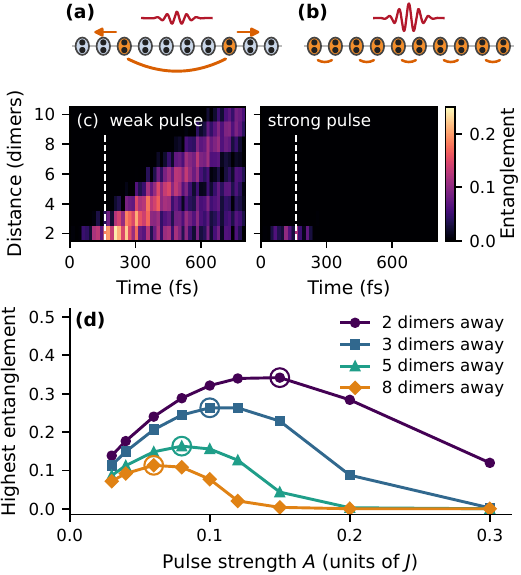}
\caption{\label{fig:main}Less light sends entanglement farther. (a)~A weak pulse creates few pairs, which fly apart and entangle distant dimers. (b)~A strong pulse fills the chain, and pairs cannot separate. (c)~Entanglement $E(r,t)$ for $A=0.06$ (left) and $A=0.30$ (right). The dashed line marks the end of the pulse. (d)~Highest entanglement up to $t=50\,\hbar/J$ (0.8~ps) against pulse strength, for four distances. Circles mark the best pulse at each distance. Zero temperature, couplings of \bcvo.}
\end{figure}

\textit{Model.---}We consider an infinite chain of spin-$1/2$ dimers,
\begin{equation}
H(t) = J\sum_d \bm S_{1,d}\cdot\bm S_{2,d} + J'(t)\sum_d \bm S_{2,d}\cdot\bm S_{1,d+1},
\label{eq:H}
\end{equation}
with $J'(t)/J=\lambda+A\sin(\Omega t)$ for $0<t<\tau$ and $J'(t)/J=\lambda$ afterwards. The pulse modulates the weak bonds, either directly or through an infrared-active phonon~\cite{Demazure2025,Yarmohammadi2021}, with frequency $\Omega=2J/\hbar$, strength $A$ and length $\tau$. The strength $A$ is the change of the exchange, not the light intensity; we assume only that it grows with the intensity. We use the couplings reported for \bcvo, $J=40.92$~meV and $J'=-11.97$~meV, so $\lambda=-0.2925$~\cite{Klyushina2016}. With these values, $A=0.10$ is a change of 4.1~meV, or 34\% of $|J'|$, so it is a strong drive. The time unit $\hbar/J$ is 16~fs and $\Omega/2\pi$ is 19.8~THz. Unless stated otherwise, $\tau=10\,\hbar/J=161$~fs.

Each isolated dimer has a singlet ground state and three triplet states at energy $J$ above it. A triplet that hops along the chain through $J'$ is called a triplon. The pulse creates triplons in pairs, on neighboring dimers and in a total singlet, $(\ket{xx}+\ket{yy}+\ket{zz})/\sqrt3$, where $x,y,z$ label the triplon flavors. The flavors of the two partners are perfectly correlated but undecided, and this is the entanglement. A single triplon has energy $J-(J'/2)\cos k$ to first order in $J'$~\cite{Barnes1999}, so the partners separate at up to $|J'|/\hbar$, about one dimer every 55~fs.

We solve Eq.~(\ref{eq:H}) with infinite time-evolving block decimation (iTEBD)~\cite{Vidal2007}, with one dimer per site and up to 120 states per bond. Convergence tests are given in the Supplemental Material~\cite{SM}. We measure the entanglement between dimers $0$ and $r$ by the logarithmic negativity $E(r)$ (base 2) of their reduced density matrix~\cite{Peres1996,Vidal2002}.

\textit{A stronger pulse sends less.---}A weak pulse launches entanglement that moves outward as a front [Fig.~\ref{fig:main}(c)]. It reaches ten dimers within $50\,\hbar/J$ of the start of the pulse. A pulse five times stronger creates about 13 times more triplons, yet almost no entanglement gets beyond two dimers. The strong pulse does create more entanglement in total: $14\,\hbar/J$ after the pulse, the entropy between the two halves of the chain is 3.0 bits, against 0.34 for the weak pulse~\cite{SM}. But it is not shared between two distant dimers.

The highest entanglement reached at a given distance is a nonmonotonic function of the pulse strength [Fig.~\ref{fig:main}(d)]. At five dimers it rises from 0.09 at $A=0.03$ to 0.16 at $A=0.08$, falls to 0.04 at $A=0.15$, and is zero at $A=0.30$. The best of the nine strengths decreases with distance, from 0.15 at two dimers to 0.08 at five and 0.06 at eight.

\begin{figure}[t]
\includegraphics[width=\columnwidth]{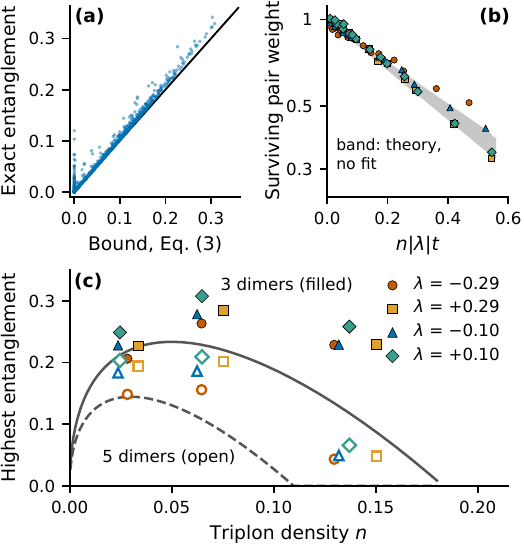}
\caption{\label{fig:why}Why entanglement gets stuck. (a)~Exact entanglement against the bound of Eq.~(\ref{eq:bound}), for twelve pulses, all times and distances 2 to 7. (b)~Surviving pair weight after the pulse against $n|\lambda|t$ ($t$ in units of $\hbar/J$), at four couplings. The band is the range of Eq.~(\ref{eq:rate}) over the twelve runs. (c)~Highest entanglement after the pulse against density, at three and five dimers. Symbols: iTEBD, with colors as in (b). Lines: Eq.~(\ref{eq:law}) for three (solid) and five (dashed) dimers, without a fit.}
\end{figure}

\textit{Pairs against strangers.---}The crossover follows from the two-dimer density matrix $\rho$. Let $s$ be the singlet and $t_a$ a triplon of flavor $a$. We define the pair amplitude and the probability of an unpaired triplon, a stranger:
\begin{align}
c_a(r) &= \langle ss|\rho|t_at_a\rangle, \nonumber\\
P_a(r) &= \tfrac12\big(\langle st_a|\rho|st_a\rangle+\langle t_as|\rho|t_as\rangle\big).
\label{eq:cp}
\end{align}
Partial transposition moves $c_a$ into the block spanned by $\ket{st_a}$ and $\ket{t_as}$, whose diagonal entries are the stranger probabilities. The block has a negative eigenvalue if $|c_a|>P_a$. Restricting $\rho$ to these three blocks cannot increase the negativity, so
\begin{equation}
E(r)\ge\log_2\Big[1+2\sum_a\max\big(0,|c_a|-P_a\big)\Big].
\label{eq:bound}
\end{equation}
The proof is given in the End Matter. The bound is positive when the pair amplitude exceeds the strangers. It reproduces the exact result for twelve pulses, without a fit, to 0.008 (rms) [Fig.~\ref{fig:why}(a)].

The density dependence is now clear. The pair amplitude is a quantum amplitude and grows as $\sqrt n$, while the strangers are a probability and grow as $n$. At distance $r$ the amplitude is spread over about $r$ dimers, so it scales as $\sqrt{n/r}$. The two are equal at a range $r^*\propto 1/n$. A brighter pulse makes more pairs but a shorter range.

\textit{Collisions break pairs.---}Strangers also destroy the pair amplitude itself. In one dimension, a triplon cannot avoid those in its path. Collisions of entangled pairs after a quench have been treated with the exact scattering matrix in the sine-Gordon model~\cite{Moca2017} and in a spin-1 chain~\cite{Werner2019}. Here we compute the loss of pair amplitude from the exact two-triplon problem. The weak bond gives triplons a hopping $-J'/4$ and, on neighboring dimers, an interaction $-J'/2$, $-J'/4$ and $+J'/4$ for total spin $S=0$, 1 and 2. All of them scale with $J'$, so their ratio is a pure number. With $\Delta_S=1,\,1/2,\,-1/2$, two hard-core triplons scatter with (see End Matter)
\begin{equation}
\Smat_S(k_1,k_2)=-\frac{1+e^{i(k_1+k_2)}-2\Delta_S e^{ik_2}}{1+e^{i(k_1+k_2)}-2\Delta_S e^{ik_1}}.
\label{eq:S}
\end{equation}
A pair survives a collision coherently only if the triplon passes the stranger with both flavors unchanged. Averaged over the stranger's flavor, the amplitude for this is $F=(\Smat_0-3\Smat_1+5\Smat_2)/9$, and the pair amplitude at momentum $k$ decays at the rate
\begin{equation}
\gamma_k=2n\sum_{k'}p(k')\,|v_k-v_{k'}|\,\big[1-\Rea F(k,k')\big],
\label{eq:rate}
\end{equation}
where $p(k)$ is the triplon momentum distribution and $v_k$ the velocity. In units of the distance traveled, $|\lambda|t$, this rate contains no material parameter. To lowest order in $\lambda$, all weakly coupled dimer chains lose pairs in the same way, for either sign of $J'$.

Figure~\ref{fig:why}(b) tests this at $\lambda=\pm0.2925$ and $\pm0.1$. The pair weight, defined as the squared pair amplitude summed over distance, decays as $\exp(-\kappa n|\lambda|t)$. The data give $\kappa=1.80$ and Eq.~(\ref{eq:rate}) gives 1.83, with $n$ and $p(k)$ taken from the simulation and no fitted parameter. The agreement is weakest at $\lambda=-0.2925$, where the slopes are 1.54 and 1.70. A cruder rule, in which every collision destroys the pair amplitude ($F=0$), describes the data almost as well. The test therefore supports the collision picture and its universal scale, but does not resolve the interaction in detail.

\textit{A simple law.---}Both effects combine in one formula. A pulse leaves $n/2$ pairs per dimer. When their amplitude is spread evenly over $r$ dimers and reduced by collisions on the way, Eq.~(\ref{eq:bound}) becomes
\begin{equation}
E(r)\approx\log_2\!\Big[1+2\max\!\Big(0,\sqrt{\tfrac{3n}{2r}}\,e^{-\kappa nr/2}-n\Big)\Big].
\label{eq:law}
\end{equation}
With $\kappa=1.83$ from Eq.~(\ref{eq:rate}) there is no fitted parameter. The difference in the bracket depends on density and distance through $nr$ and a prefactor $1/r$, which gives two simple rules. The estimate vanishes at the range
\begin{equation}
r^*\approx0.55/n,
\label{eq:range}
\end{equation}
and is largest for a target at distance $r$ when $n\approx0.15/r$. Doubling the distance requires half the density.

Figure~\ref{fig:why}(c) compares Eq.~(\ref{eq:law}) with the simulations. The highest entanglement rises and falls with $n$ in the same way at all four couplings, as the formula predicts. Equation~(\ref{eq:law}) is an estimate: at three to five dimers it is lower than the exact values by 0.07 on average and by up to 0.15, mostly at high density. It averages over the pair front, where the amplitude is largest, so $r^*$ is a conservative scale, not an upper limit: for $A=0.10$, with $r^*=8.5$, 0.03 still arrives at ten dimers. The best density in the simulations also scales as $1/r$ up to nine dimers, with a larger prefactor of 0.23 to 0.28~\cite{SM}. Pulses of different strength and length but similar density also agree. At $\lambda=-0.2925$, three pulses with $\tau=5$, 10 and $20\,\hbar/J$ and $n$ between 0.065 and 0.080 give 0.27, 0.26 and 0.25 at three dimers. A longer, weaker pulse thus does the same job, up to about $\tau=20\,\hbar/J$ at this distance. A pulse with $\tau=40\,\hbar/J$ gives less at three dimers but matches a short one at seven to ten~\cite{SM}.

\begin{figure}[t]
\includegraphics[width=\columnwidth]{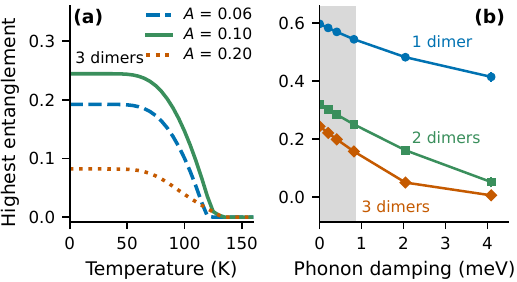}
\caption{\label{fig:heat}The effect survives heat and phonons. (a)~Highest entanglement three dimers away against temperature, for three pulse strengths. (b)~Highest entanglement at one, two and three dimers against phonon damping, for $A=0.10$ at zero temperature. Bars are bootstrap errors over 20 noise runs. The gray band is the damping allowed by the neutron resolution at 3.5~K~\cite{Klyushina2016}.}
\end{figure}

\textit{Heat and phonons.---}Heat adds strangers that are present before the pulse, with density $\nth=3e^{-J/T}/(1+3e^{-J/T})$ ($k_B=1$). We simulate them exactly on a ring of 10 dimers, up to $8\,\hbar/J$ after the pulse, before the pairs meet again around the ring.

The entanglement three dimers away is nearly unchanged up to 60~K and drops steeply above 80~K [Fig.~\ref{fig:heat}(a)]. For $A=0.10$ it is 0.24 at zero temperature and 0.15 at 100~K, where $\nth=0.025$. The strong pulse, $A=0.20$, still gives less at 100~K, namely 0.04. Above about 125~K almost no entanglement remains at this distance for any of the three pulses.

Lattice vibrations shake the strong bonds and blur the phase between singlet and triplon. We model them as white noise on each $J$, which damps the pair amplitude as $\exp(-\gamma t/\hbar)$, where $\gamma$ is also the energy width of a single triplon. A damping of 0.82~meV lowers the entanglement at three dimers from 0.24 to 0.16, and 4.1~meV removes almost all of it [Fig.~\ref{fig:heat}(b)]. In \bcvo\ the triplon line at 3.5~K is no wider than the instrumental resolution of 0.86~meV, and a spin-only model describes its shape up to 200~K~\cite{Klyushina2016}. With both effects, at 100~K and $\gamma=0.41$~meV, the entanglement at three dimers is 0.10.

\begin{figure}[t]
\includegraphics[width=\columnwidth]{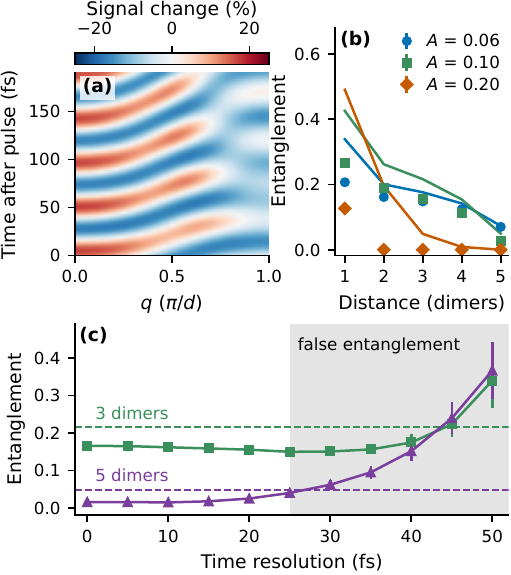}
\caption{\label{fig:xray}X-ray detection. (a)~Change of the signal $S(q,t)$ after a pulse with $A=0.10$, at 20~fs resolution. (b)~Entanglement read from the signal with Eq.~(\ref{eq:witness}) (symbols) and true value (lines), against distance, for three pulse strengths. (c)~Value read at three and five dimers against time resolution, for $A=0.10$. Dashed lines are the true values. In the gray region the witness can exceed the true value and report false entanglement.}
\end{figure}

\textit{How to see it.---}Equation~(\ref{eq:bound}) can be turned into a measurement. The spin difference $\bm D=\bm S_1-\bm S_2$ of a dimer creates or removes exactly one triplon. The correlation $G_r=\langle\bm D_0\cdot\bm D_r\rangle$ between dimers $0$ and $r$ is therefore
\begin{align}
G_r(t)&=2\,\Rea c(r,t)+2\,\Rea h(r,t), \nonumber\\
G_0(t)&=3-2n(t),
\label{eq:G}
\end{align}
where $c=\sum_a c_a$ turns at frequency $2J/\hbar$ and $h$ describes the slow hopping of single triplons. X-ray scattering measures the Fourier sum $S(q,t)=G_0+2\sum_{r\ge1}G_r\cos(qr)$. Its beat at $2J/\hbar$ gives $|c(r)|$, and its momentum average gives $n$. Because the strangers cannot outnumber all triplons, $\sum_aP_a\le n$, and measured quantities alone provide a witness: if $|c(r)|>n$, then
\begin{equation}
E(r)\ge\log_2\big[1+2\big(|c(r)|-n\big)\big]>0 .
\label{eq:witness}
\end{equation}

The condition $|c|>n$ has the form of the known criterion for pairs of bosonic modes~\cite{Busch2014,Robertson2017}. Here it applies to two dimers at a chosen distance and gives a lower bound on the negativity.

We test this on simulated data with nine momenta, 1\% noise and 20~fs time resolution (Fig.~\ref{fig:xray}). On average over the noise, the witness stays below the true entanglement. It detects the two weaker pulses out to five dimers, and the strong pulse only between neighbors. The central result, less light sends entanglement farther, is thus visible in the data themselves.

The main requirement is time resolution. One beat lasts 50.5~fs in \bcvo. The witness is reliable up to about 25~fs, and from 35~fs on it reports false entanglement at five dimers [Fig.~\ref{fig:xray}(c)]. A recent time-resolved x-ray experiment on a cuprate reached about 150~fs~\cite{CuprateRIXS2025}. The momentum range is not a limit, since the zone boundary at $0.78~\text{\AA}^{-1}$ lies within reach of the copper $L_3$ edge. In copper nitrate, an alternating chain with $J=0.443$~meV~\cite{CopperNitrate2016}, one beat lasts 4.7~ps and present resolution would suffice, at the price of temperatures near 1~K.

\textit{Conclusions.---}Entanglement launched by a light pulse in a dimerized magnet has a finite range, and more light makes this range shorter. The reason is simple: pair amplitudes grow as the square root of the density, strangers grow linearly, and collisions remove the pairs. The sudden loss of entanglement between separated regions is known from free models after a quench~\cite{Coser2014}, and collisions of gapped excitations control thermal decoherence in spin chains~\cite{Damle1998}. Here the two combine, and the pulse strength selects between traveling and trapped entanglement.

The argument uses only pair creation, hard-core collisions and a flavor that the partners share. We therefore expect similar behavior in other gapped magnets, such as spin ladders. In two dimensions triplons can avoid each other, and whether the range still shrinks is an open question.

\begin{acknowledgments}
During the preparation of this work the author used Claude (Anthropic) to develop
and run the analysis, simulation and plotting code, to assist with derivations and
numerical checks, and to draft and edit parts of the text. The author reviewed,
tested and edited all outputs and takes full responsibility for the content of
this article.
\end{acknowledgments}

\bibliography{references}

\onecolumngrid
\vspace{2pt}
\begin{center}\textbf{\large End Matter}\end{center}
\vspace{0pt}
\twocolumngrid

\textit{Appendix A: Entanglement bound.---}The logarithmic negativity is $E=\log_2(1+2\mathcal N)$, where $\mathcal N$ is the sum of the absolute values of the negative eigenvalues of the partial transpose $\rho^{\Gamma}$~\cite{Vidal2002}. Let $\Pi_a$ project onto the two states $\ket{st_a}$ and $\ket{t_as}$. The three projectors are orthogonal. For any Hermitian matrix, keeping only orthogonal diagonal blocks cannot increase the sum of negative parts, because
\begin{equation}
\mathcal N=\max_{0\le X\le1}\big[-\mathrm{Tr}(X\rho^{\Gamma})\big]
\end{equation}
and a block-diagonal $X$ is a restricted choice. In each block,
\begin{equation}
\Pi_a\rho^{\Gamma}\Pi_a=\begin{pmatrix}\langle st_a|\rho|st_a\rangle & c_a\\ c_a^* & \langle t_as|\rho|t_as\rangle\end{pmatrix}.
\end{equation}
The off-diagonal entry is the pair amplitude, because partial transposition exchanges $\langle ss|\rho|t_at_a\rangle$ with $\langle st_a|\rho^{\Gamma}|t_as\rangle$. With $\delta_a$ half the difference of the two diagonal entries, the lower eigenvalue is $P_a-\sqrt{\delta_a^2+|c_a|^2}\le P_a-|c_a|$, and summing over $a$ gives Eq.~(\ref{eq:bound}). In the reflection-symmetric chain studied here $\delta_a=0$. Each $P_a$ is the probability of a triplon $a$ on one dimer and none on the other, averaged over the two dimers, so $\sum_aP_a\le n$, which gives the witness of Eq.~(\ref{eq:witness}).

\textit{Appendix B: Two-triplon scattering.---}The spins of a dimer act on singlet and triplet as $S^a_{1,2}=\pm\frac12(t_a^\dagger s+s^\dagger t_a)+\frac12T^a$, where $\bm T$ is the spin-1 operator of the triplet~\cite{Sachdev1990}. The weak bond then contains a hopping $-(J'/4)(t^\dagger_{a,d+1}t_{a,d}+\mathrm{H.c.})$ and an interaction $(J'/4)\,\bm T_d\cdot\bm T_{d+1}$. For two triplons on neighboring dimers $\bm T_d\cdot\bm T_{d+1}=-2,-1,+1$ for total spin $S=0,1,2$, which gives the interactions $V_S=-J'/2,\,-J'/4,\,+J'/4$. Terms that change the triplon number are off resonant after the pulse and enter only at higher order in $\lambda$.

With $x_1<x_2$, the two-body wave function is
\begin{equation}
\psi=e^{i(k_1x_1+k_2x_2)}+\Smat_S\,e^{i(k_2x_1+k_1x_2)}.
\end{equation}
Two triplons cannot share a dimer, so at contact the Schr\"odinger equation reduces to
\begin{equation}
V_S\,\psi(x,x+1)=-\frac{J'}{4}\big[\psi(x,x)+\psi(x+1,x+1)\big].
\end{equation}
Solving for $\Smat_S$ gives Eq.~(\ref{eq:S}) with $\Delta_S=V_S/(-J'/2)$.

The flavor state is symmetric under exchange for $S=0,2$ and antisymmetric for $S=1$. In terms of particles that keep their momentum, the amplitude is therefore $\Smat_0$, $-\Smat_1$ and $\Smat_2$. The stranger is unpolarized, because its partner is elsewhere. The amplitude to leave its flavor and that of the pair member unchanged is the average over the $2S+1$ states of each channel,
\begin{equation}
F=\tfrac19\big(\Smat_0-3\Smat_1+5\Smat_2\big).
\end{equation}
For two triplons at the band center, $k=\pm\pi/2$, this is $F=-2/15+3i/5$.

\textit{Appendix C: Loss rate.---}A pair member with momentum $k$ meets strangers of momentum $k'$ at the rate $n\,p(k')\,|v_k-v_{k'}|$. Strangers are created at independent positions, so the number of encounters is Poisson distributed. Each encounter multiplies the pair amplitude by $F$, and the average over encounters is
\begin{equation}
\Big\langle\prod F\Big\rangle=\exp\Big[-nt\sum_{k'}p(k')|v_k-v_{k'}|(1-F)\Big].
\end{equation}
The imaginary part of $F$ only shifts the phase. Both partners collide, which gives the factor 2 in Eq.~(\ref{eq:rate}). The pair weight decays at $2\gamma_k$. If all triplons moved at the band center, $\kappa$ would be $2(1-\Rea F)=34/15\approx2.27$. The pulse also creates slower triplons, which meet fewer strangers, and with the simulated $p(k)$ the result is 1.83. The derivation assumes a dilute gas and neglects correlations between successive collisions.

\textit{Appendix D: Simple law.---}Let $\psi_r$ be the amplitude for a pair at distance $r$, so that $\sum_a|c_a|=\sqrt3\,|\psi_r|$. With $n/2$ pairs per dimer, $\sum_r|\psi_r|^2=n/2$. If the weight is spread evenly up to the distance $r$ of the front, $|\psi_r|^2=n/(2r)$. The front needs the time $t=r\hbar/|J'|$, so collisions reduce the weight by $e^{-\kappa nr}$. Replacing $\sum_aP_a$ by its upper limit $n$ gives Eq.~(\ref{eq:law}). In terms of $y=nr$, the difference in the bracket is $f(y)/r$ with
\begin{equation}
f(y)=\sqrt{3y/2}\;e^{-\kappa y/2}-y .
\end{equation}
For $\kappa=1.83$, $f$ vanishes at $y=0.55$ and is largest at $y=0.15$.

\end{document}


\title{Supplemental Material for\\ ``Less light sends entanglement farther in a quantum magnet''}
\author{J. Vahedi}
\email[]{javahedi@gmail.com}
\affiliation{Department of Physics and Earth Sciences and
Department of Computer Science, Constructor University, 28759 Bremen, Germany}
\date{\today}
\maketitle

This Supplement has two parts. Sections~\ref{sec:dimer} to \ref{sec:xraytheory} derive the equations of the Letter step by step, starting from a single dimer. Sections~\ref{sec:conv} to \ref{sec:xraysim} give the numerical details. Equations~(1) to (9) and Figs.~1 to 4 are those of the Letter; numbers with an S belong to this Supplement.

Energies are in units of $J$ and times in units of $\hbar/J$ unless stated otherwise. $A$ is the pulse strength, $\tau$ its length, $n$ the triplon density and $E(r)$ the logarithmic negativity between two dimers at distance $r$. Triplon energies are measured from the state without triplons.

\section{From one dimer to a moving triplon}
\label{sec:dimer}

\subsection{One dimer}

Two spins coupled by $J\,\bm S_1\cdot\bm S_2$ have total spin $S=0$ or 1. Since $\bm S_1\cdot\bm S_2=\frac12[S(S+1)-\frac32]$, the energies are
\begin{equation}
E_s=-\tfrac34J,\qquad E_t=+\tfrac14J,
\end{equation}
so the triplet lies $J$ above the singlet [Fig.~\ref{fig:S1}(a)]. We use the singlet and the three real (Cartesian) triplet states
\begin{equation}
\ket s=\frac{\ket{\uparrow\downarrow}-\ket{\downarrow\uparrow}}{\sqrt2},\quad
\ket{t_x}=\frac{\ket{\downarrow\downarrow}-\ket{\uparrow\uparrow}}{\sqrt2},\quad
\ket{t_y}=\frac{i(\ket{\uparrow\uparrow}+\ket{\downarrow\downarrow})}{\sqrt2},\quad
\ket{t_z}=\frac{\ket{\uparrow\downarrow}+\ket{\downarrow\uparrow}}{\sqrt2}.
\end{equation}
The label $a=x,y,z$ is the flavor. The state $\ket{t_a}$ has zero spin along the axis $a$. In this basis one spin acts very simply on the singlet:
\begin{equation}
S_1^a\ket s=+\tfrac12\ket{t_a},\qquad S_2^a\ket s=-\tfrac12\ket{t_a}.
\label{eq:Sone}
\end{equation}
The sign differs because the singlet is odd under exchange of the two spins. On the full four-state space of a dimer~\cite{Sachdev1990},
\begin{equation}
S^a_{1,2}=\pm\tfrac12\big(\ket{t_a}\bra{s}+\ket{s}\bra{t_a}\big)+\tfrac12T^a,
\label{eq:Sop}
\end{equation}
where $\bm T=\bm S_1+\bm S_2$ is the total spin, which acts only on the triplet.

\subsection{Two coupled dimers}

Dimers $d$ and $d+1$ are coupled by $J'\,\bm S_{2,d}\cdot\bm S_{1,d+1}$. Inserting Eq.~(\ref{eq:Sop}) gives four kinds of terms.
\begin{enumerate}
\item \textit{Hopping.} The product of the two first terms contains $-\frac{J'}4\ket{s\,t_a}\bra{t_a\,s}+\mathrm{H.c.}$ A triplon moves by one dimer with amplitude $-J'/4$ and keeps its flavor.
\item \textit{Pair creation.} The same product contains $-\frac{J'}4\sum_a\ket{t_at_a}\bra{ss}+\mathrm{H.c.}$ It costs the energy $2J$. A pulse at $\hbar\Omega=2J$ makes it resonant and creates the state $(\ket{xx}+\ket{yy}+\ket{zz})/\sqrt3$. After the pulse it is off resonant.
\item \textit{Interaction.} The product of the two last terms is $\frac{J'}4\,\bm T_d\cdot\bm T_{d+1}$. It acts only when both dimers carry a triplon.
\item \textit{Mixed terms.} The products of a first and a last term change the triplon number by one. They cost the energy $J$.
\end{enumerate}
Terms that change the triplon number enter the energies only at second order in $J'/J$. To first order, only hopping and interaction remain.

\subsection{One triplon}

\begin{figure}[h]
\includegraphics{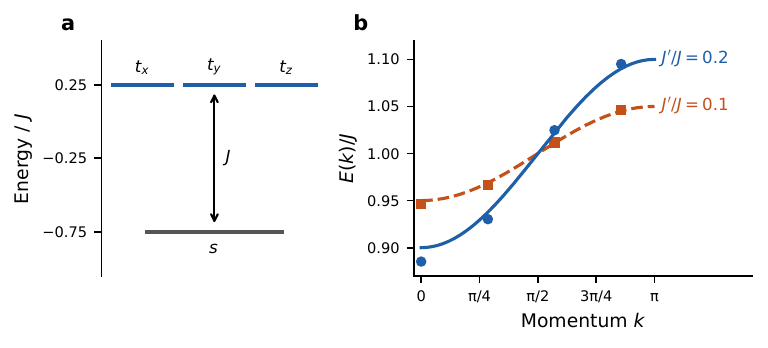}
\caption{\label{fig:S1}From one dimer to a triplon band. (a)~Levels of one dimer. (b)~Triplon energy for two couplings. Lines: Eq.~(\ref{eq:band}). Symbols: exact energies of a ring of 7 dimers, measured from the ground state.}
\end{figure}

A single triplon obeys $E\psi_d=J\psi_d-\frac{J'}4(\psi_{d+1}+\psi_{d-1})$. The plane wave $\psi_d=e^{ikd}$ gives
\begin{equation}
E(k)=J-\frac{J'}2\cos k,\qquad v_k=\frac1\hbar\frac{dE}{dk}=\frac{J'}{2\hbar}\sin k .
\label{eq:band}
\end{equation}
The highest speed is $|J'|/2\hbar$, at the band center $k=\pm\pi/2$. Two partners with opposite momenta therefore separate at up to $|J'|/\hbar$, the value used in the Letter. Figure~\ref{fig:S1}(b) compares Eq.~(\ref{eq:band}) with the exact energies of a ring of 7 dimers. The difference is at most $0.004J$ at $J'/J=0.1$ and $0.015J$ at $J'/J=0.2$, as expected for a second-order error.

\section{Two triplons: interaction, scattering and collision loss}
\label{sec:scatt}

\subsection{Interaction of neighbors}

Two neighboring triplons have total spin $S=0$, 1 or 2. From $\bm T_d\cdot\bm T_{d+1}=\frac12[S(S+1)-4]=-2,-1,+1$,
\begin{equation}
V_0=-\frac{J'}2,\qquad V_1=-\frac{J'}4,\qquad V_2=+\frac{J'}4 .
\label{eq:V}
\end{equation}
In terms of flavors, $\bm T_d\cdot\bm T_{d+1}\ket{xy}=\ket{yx}$ and $\bm T_d\cdot\bm T_{d+1}\ket{xx}=-\ket{yy}-\ket{zz}$. Neighbors can thus exchange their flavors, and two equal flavors can turn into another equal pair.

\subsection{Scattering in the center-of-mass frame}

Consider momenta $k$ and $-k$ and let $r\ge1$ be the distance. Either triplon can hop, so the relative motion has twice the hopping of Eq.~(\ref{eq:band}):
\begin{align}
r\ge2:&\quad E\psi_r=2J\psi_r-\tfrac{J'}2(\psi_{r+1}+\psi_{r-1}), \label{eq:far}\\
r=1:&\quad E\psi_1=(2J+V_S)\psi_1-\tfrac{J'}2\psi_2 . \label{eq:near}
\end{align}
There is no $\psi_0$ in the second line because two triplons cannot share a dimer. The two lines take the same form if we define a fictitious $\psi_0$ by
\begin{equation}
\psi_0=\Delta_S\psi_1,\qquad \Delta_S=-\frac{2V_S}{J'}=1,\ \tfrac12,\ -\tfrac12\quad (S=0,1,2).
\label{eq:bc}
\end{equation}
All the physics of the collision is in this boundary condition. Since hopping and interaction both scale with $J'$, the number $\Delta_S$ contains neither the size nor the sign of $J'$. This is why the loss constant $\kappa$ of the Letter is the same for all weakly coupled chains.

An incoming and a reflected wave, $\psi_r=e^{-ikr}+\Smat_Se^{ikr}$, solve Eq.~(\ref{eq:far}) with $E=2J-J'\cos k$. Equation~(\ref{eq:bc}) then gives $1+\Smat_S=\Delta_S(e^{-ik}+\Smat_Se^{ik})$, or
\begin{equation}
\Smat_S(k)=-\frac{1-\Delta_Se^{-ik}}{1-\Delta_Se^{ik}} .
\label{eq:Scm}
\end{equation}
This is Eq.~(4) for $k_1=-k_2=k$. For general momenta, the same steps with $\psi=e^{i(k_1x_1+k_2x_2)}+\Smat_Se^{i(k_2x_1+k_1x_2)}$ give Eq.~(4). Because $|\Smat_S|=1$, no probability is lost in a channel of fixed $S$: the collision changes only a phase. The three phases differ, and this is what changes the flavors.

\subsection{Pass or bounce}

\begin{figure}[h]
\includegraphics{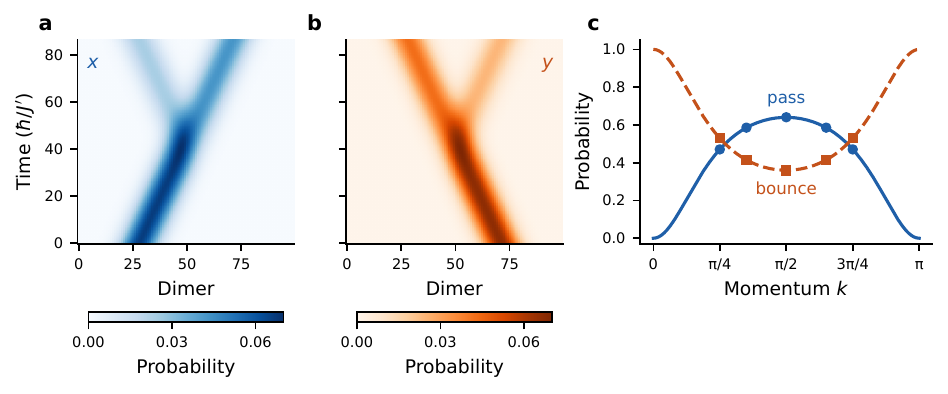}
\caption{\label{fig:S2}Collision of an $x$ triplon with a $y$ triplon. (a),(b)~Probability to find the $x$ and the $y$ triplon on each dimer, for $k=\pi/2$ and $J'>0$. The strong outgoing branch has passed, the weak one has bounced. (c)~Pass and bounce probabilities. Lines: Eq.~(\ref{eq:TR}). Symbols: wave packets on 100 dimers with the first-order Hamiltonian.}
\end{figure}

Let an $x$ triplon meet a $y$ triplon. The state $\ket{xy}$ is an equal mixture of $S=2$ (even under exchange of the flavors) and $S=1$ (odd). The amplitudes to pass through each other with unchanged flavors, and to bounce back, are
\begin{equation}
\mathcal T=\tfrac12(\Smat_2-\Smat_1),\qquad \mathcal R=\tfrac12(\Smat_2+\Smat_1),
\end{equation}
and in the center-of-mass frame Eq.~(\ref{eq:Scm}) gives
\begin{equation}
|\mathcal T|^2=\frac{16\sin^2k}{9+16\sin^2k},\qquad |\mathcal R|^2=\frac9{9+16\sin^2k}.
\label{eq:TR}
\end{equation}
At the band center, $\mathcal T=4i/5$ and $\mathcal R=-3/5$: the triplons pass with probability 64\% and bounce with 36\%. Slow triplons ($k\to0$) always bounce. Figure~\ref{fig:S2} shows a wave-packet simulation of such a collision. The simulated pass probabilities are 0.470, 0.586 and 0.641 at $k/\pi=0.25$, 0.35 and 0.5, against 0.471, 0.585 and 0.640 from Eq.~(\ref{eq:TR}).

Equal flavors contain $S=0$ and $S=2$. With $\ket{xx}=\frac1{\sqrt3}\ket{S{=}0}+\sqrt{\frac23}\ket{S{=}2}$,
\begin{equation}
\mathcal A(xx\to xx)=\tfrac13(\Smat_0+2\Smat_2),\qquad
\mathcal A(xx\to yy)=\mathcal A(xx\to zz)=\tfrac13(\Smat_0-\Smat_2).
\end{equation}
At the band center the three probabilities are 20\%, 40\% and 40\%. Most collisions of equal flavors change the flavor.

\subsection{From one collision to the loss rate}

A pair keeps its amplitude only if a collision leaves the flavors of both the pair member and the stranger unchanged. A stranger has a random flavor. It is equal to that of the pair member with probability 1/3 and different with probability 2/3, so the average amplitude is
\begin{equation}
F=\tfrac13\,\mathcal A(xx\to xx)+\tfrac23\,\mathcal T=\tfrac19(\Smat_0-3\Smat_1+5\Smat_2).
\label{eq:F}
\end{equation}
At the band center $F=-2/15+3i/5$, so $1-\mathrm{Re}\,F=17/15$.

A pair member of momentum $k$ meets strangers of momentum $k'$ at the rate $\nu=n\,p(k')|v_k-v_{k'}|$. If the encounters are independent, their number $m$ in a time $t$ follows a Poisson distribution, and
\begin{equation}
\sum_m e^{-\nu t}\frac{(\nu t)^m}{m!}F^m=e^{-\nu t(1-F)} .
\end{equation}
The modulus decays at the rate $\nu(1-\mathrm{Re}\,F)$. The sum over $k'$ and a factor 2 for the two partners give Eq.~(5). As an example, let all triplons move at the band center, half of them in each direction. A pair member then meets only the half that moves against it, at relative speed $|J'|/\hbar$. This gives $\gamma_k=\frac{17}{15}n|J'|/\hbar$. The pair weight is a square and decays twice as fast, so $\kappa=34/15\approx2.27$. The slower triplons that a real pulse also creates reduce this to the value 1.83 of the Letter.

\subsection{Bound states}

\begin{figure}[h]
\includegraphics{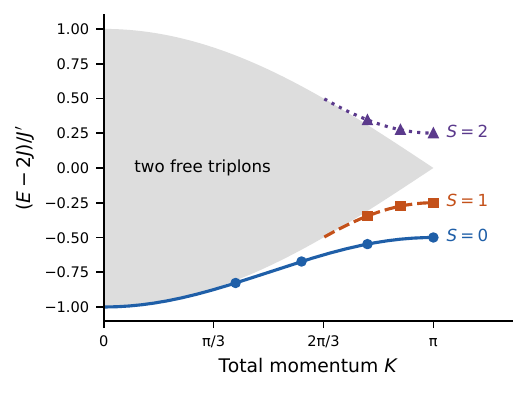}
\caption{\label{fig:S3}Two-triplon energies to first order in $J'$, for $J'>0$. Gray: two free triplons. Lines: Eq.~(\ref{eq:bound}). Symbols: numerical solution of the relative motion on 400 sites.}
\end{figure}

The same boundary condition gives bound states. For total momentum $K$ the relative hopping is $-\frac{J'}2\cos\frac K2$. A decaying solution $\psi_r\propto[\cos(K/2)/\Delta_S]^r$ exists if $|\Delta_S|>\cos(K/2)$, with energy
\begin{equation}
E_S(K)=2J-\frac{J'}2\left[\Delta_S+\frac{\cos^2(K/2)}{\Delta_S}\right].
\label{eq:bound}
\end{equation}
For $S=0$ it exists at every $K\ne0$, and for $S=1$ and 2 only for $K>2\pi/3$ (Fig.~\ref{fig:S3}). For $J'>0$ the $S=0$ and $S=1$ states lie below the band of free pairs, by $J'/2$ and $J'/4$ at $K=\pi$, in agreement with Ref.~\cite{Barnes1999}, and the $S=2$ state lies above it. For $J'<0$, as in \bcvo, the picture is turned upside down. Two triplons that arrive from far apart cannot be captured, because energy and momentum are conserved, so bound states do not enter Eq.~(5).

\section{Pairs, strangers and the entanglement bound}
\label{sec:bound}

\subsection{What the two-dimer density matrix contains}

Two dimers at distance $r$ have $4\times4=16$ basis states. Only a few entries of their density matrix $\rho$ matter here. The pair amplitude $c_a=\bra{ss}\rho\ket{t_at_a}$ is a coherence between ``no triplon'' and ``one triplon of flavor $a$ on each dimer''. It is large if both triplons come from the same pair. The probabilities $\bra{st_a}\rho\ket{st_a}$ and $\bra{t_as}\rho\ket{t_as}$ describe a triplon whose partner is on neither of the two dimers, a stranger.

\subsection{Partial transpose}

The partial transpose acts on the second dimer only~\cite{Peres1996,Vidal2002}: $\bra{ij}\rho^\Gamma\ket{kl}=\bra{il}\rho\ket{kj}$. For a state without entanglement, $\rho^\Gamma$ has no negative eigenvalue. The rule moves the pair amplitude,
\begin{equation}
\bra{st_a}\rho^\Gamma\ket{t_as}=\bra{ss}\rho\ket{t_at_a}=c_a ,
\end{equation}
while diagonal entries stay in place. In the two states $\ket{st_a}$, $\ket{t_as}$ we therefore find the block
\begin{equation}
B_a=\begin{pmatrix}p_1&c_a\\c_a^*&p_2\end{pmatrix},\qquad p_1=\bra{st_a}\rho\ket{st_a},\quad p_2=\bra{t_as}\rho\ket{t_as}.
\end{equation}
Pairs sit off the diagonal and strangers on it. In a reflection-symmetric chain $p_1=p_2=P_a$, the eigenvalues are $P_a\pm|c_a|$, and one of them is negative exactly when $|c_a|>P_a$: the pair amplitude must exceed the strangers.

\subsection{From three blocks to the bound}

Let $\mathcal N$ be the sum of $|\lambda_i|$ over the negative eigenvalues of $\rho^\Gamma$. It can be written as
\begin{equation}
\mathcal N=\max_{0\le X\le1}\big[-\mathrm{Tr}(X\rho^\Gamma)\big],
\end{equation}
because the best $X$ projects on all negative eigenvectors. Any other allowed $X$ gives a smaller or equal value. We choose the $X$ that projects on the negative eigenvector of each block $B_a$ that has one. The three blocks share no basis state, so their contributions add:
\begin{equation}
\mathcal N\ge\sum_a\max(0,|c_a|-P_a).
\end{equation}
With $E=\log_2(1+2\mathcal N)$ this is Eq.~(3).

\textit{Without reflection symmetry.} If $p_1\ne p_2$, the lower eigenvalue of $B_a$ is $m-\sqrt{\delta^2+|c_a|^2}$ with $m=\frac12(p_1+p_2)$ and $\delta=\frac12(p_1-p_2)$. It is at most $m-|c_a|$. With the arithmetic mean $P_a=m$ of Eq.~(2) the bound therefore holds for any state. It would not hold in general with the geometric mean $\sqrt{p_1p_2}$, which is smaller. In all states of the Letter $p_1=p_2$, and the two means are equal.

\subsection{Worked example}

\begin{figure}[h]
\includegraphics{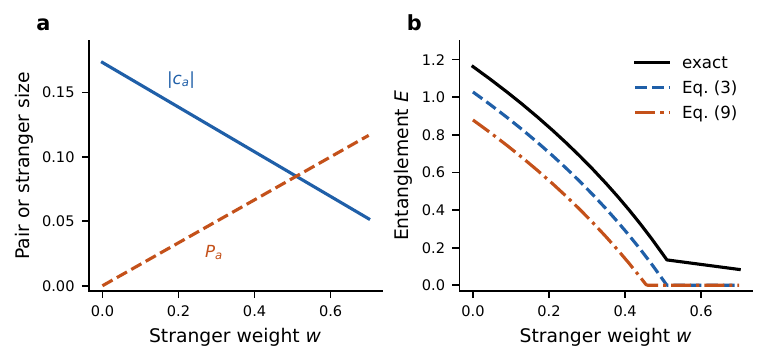}
\caption{\label{fig:S4}Pair against strangers in the state of Eq.~(\ref{eq:toy}) with $q=0.1$. (a)~Pair amplitude and stranger probability. (b)~Exact logarithmic negativity and the two lower bounds, Eqs.~(3) and (9) of the Letter.}
\end{figure}

We mix one shared pair with strangers,
\begin{equation}
\rho=(1-w)\ket\psi\bra\psi+\frac w6\sum_a\big(\ket{st_a}\bra{st_a}+\ket{t_as}\bra{t_as}\big),\qquad
\ket\psi=\sqrt{1-q}\,\ket{ss}+\sqrt{\tfrac q3}\sum_a\ket{t_at_a},
\label{eq:toy}
\end{equation}
where $q$ is the pair probability and $w$ the weight of the strangers. Then
\begin{equation}
|c_a|=(1-w)\sqrt{\frac{q(1-q)}3},\qquad P_a=\frac w6,\qquad n=(1-w)q+\frac w2 .
\end{equation}
For $q=w=0.1$ we get $|c_a|=0.156$, $P_a=0.017$ and $n=0.14$. Equation~(3) gives $E\ge\log_2(1+6\times0.139)=0.88$, and the full $16\times16$ matrix gives 1.01. A pair probability of only 10\% produces a pair amplitude of 0.156 per flavor because an amplitude grows as $\sqrt q$. Strangers enter as a probability and grow as $w$. This is the competition behind Eq.~(6). Figure~\ref{fig:S4} shows the result for all $w$. The bound reaches zero at $w=0.51$, where the exact value is still about 0.13: a zero bound does not prove that the entanglement is zero.

\section{What x rays measure}
\label{sec:xraytheory}

\subsection{The correlation \texorpdfstring{$G_r$}{Gr}}

X rays couple to the spins. The difference of the two spins of a dimer follows from Eq.~(\ref{eq:Sop}), where the $\bm T$ terms cancel:
\begin{equation}
D^a=S_1^a-S_2^a=\ket{t_a}\bra s+\ket s\bra{t_a}.
\end{equation}
It always creates or removes one triplon. In $D_0^aD_r^a$ there are thus two kinds of terms. If both dimers change in the same direction, the term connects $\ket{ss}$ with $\ket{t_at_a}$ and measures $c_a$. If they change in opposite directions, it connects $\ket{st_a}$ with $\ket{t_as}$ and measures the hopping coherence $h_a=\bra{st_a}\rho\ket{t_as}$. With $c=\sum_ac_a$ and $h=\sum_ah_a$,
\begin{equation}
G_r=\langle\bm D_0\cdot\bm D_r\rangle=2\,\mathrm{Re}\,c+2\,\mathrm{Re}\,h .
\end{equation}
On the same dimer, $\bm D^2=3-\bm T^2$ is 3 for a singlet and 1 for a triplet, so $G_0=3(1-n)+n=3-2n$. These two results are Eq.~(8).

\subsection{Separating pairs from hopping}

\begin{figure}[h]
\includegraphics{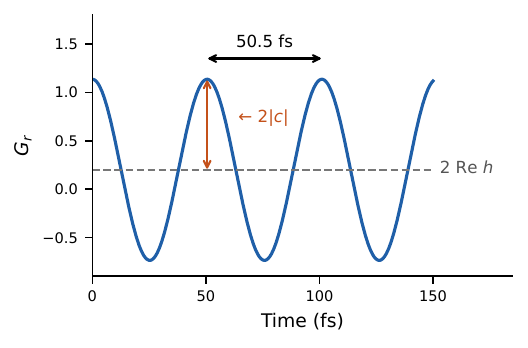}
\caption{\label{fig:S5}How the signal is read. The curve is $G_r(t)$ from Eq.~(8) for the chosen values $|c|=0.468$ and $\mathrm{Re}\,h=0.1$. It is an illustration, not a simulation of the chain.}
\end{figure}

The states $\ket{ss}$ and $\ket{t_at_a}$ differ in energy by $2J$, so $c$ turns at the frequency $2J/\hbar$. The states $\ket{st_a}$ and $\ket{t_as}$ have the same energy to zeroth order, so $h$ changes only on the slow scale $\hbar/|J'|$. The fast beat has amplitude $2|c|$ and sits on the slow background $2\,\mathrm{Re}\,h$ (Fig.~\ref{fig:S5}). Its period is $2\pi\hbar/2J=50.5$~fs for $J=40.92$~meV~\cite{Klyushina2016}.

The measured signal is $S(q)=G_0+2\sum_{r\ge1}G_r\cos qr$. Its average over $q$ is $G_0$ and gives $n$. Its cosine transform gives each $G_r$.

\subsection{The witness}

X rays give the sum $|c|$ and the density $n$, but not the individual $c_a$ and $P_a$. Two inequalities remove what is unknown. First, $\sum_a|c_a|\ge|\sum_ac_a|=|c|$. Second, $\sum_aP_a\le n$, because every stranger is also a triplon. Therefore
\begin{equation}
\sum_a\max(0,|c_a|-P_a)\ \ge\ \sum_a|c_a|-\sum_aP_a\ \ge\ |c|-n ,
\end{equation}
and Eq.~(3) becomes Eq.~(9). If the two dimers have different densities, $n$ is their mean. In the example of Eq.~(\ref{eq:toy}) with $q=w=0.1$, $|c|=0.468$ and $n=0.14$ give $E\ge0.73$, against 0.88 from Eq.~(3) and the exact 1.01. The witness is weaker, but it uses only measurable numbers.

\subsection{Time resolution}

A Gaussian time resolution of full width at half maximum $w_t$ reduces the beat by the factor
\begin{equation}
\exp\!\Big[-\frac12\Big(\frac{2J}\hbar\,\frac{w_t}{2.355}\Big)^2\Big],
\label{eq:blur}
\end{equation}
which is 0.57 at 20~fs, 0.42 at 25~fs and 0.18 at 35~fs. The analysis of Sec.~\ref{sec:xraysim} divides by this factor. Noise is divided by it as well. This is why the witness becomes unreliable when the resolution approaches the beat period.

\section{Protocol and convergence of iTEBD}
\label{sec:conv}

The chain starts in the product of singlets at $J'=0$. The weak bonds are switched on as $\lambda\sin^2(\pi t/40)$ during 20 time units, after which the pulse starts. We use one dimer per site (local dimension 4), a two-site unit cell, second-order Trotter steps of 0.1 and at most 120 states per bond. We tested the method in three ways.

\begin{enumerate}
\item \textit{Exact solution.} For $\lambda=0.1$, $A=0.2$ and $\tau=10$, we compared iTEBD with an exact simulation of a ring of 10 dimers (20 spins), up to 14 time units after the pulse. In this time a pair separates by at most 2.4 dimers, so the ring does not affect the result. $E$ differs by at most 0.0003 at one dimer and 0.0005 at two dimers, where the peak values are 0.972 and 0.245.
\item \textit{Time step.} In the same iTEBD run, halving the time step changes $E$ by at most 0.0003.
\item \textit{Bond dimension.} For $\lambda=\pm0.2925$ and $A=0.15$, 180 states and half the time step change the pair weight by at most 0.4\% and $n$ by at most 0.00015.
\end{enumerate}

\textit{Total entanglement.} The entropy between the two halves of the chain is $-\sum_i s_i^2\log_2 s_i^2$, where $s_i$ are the Schmidt values of a bond. At the start of the pulse it is 0.04 bits. After 14 time units from the end of the pulse it is 0.34 bits for $A=0.06$ and 3.0 bits for $A=0.30$ ($\lambda=-0.2925$, $\tau=10$). With 60 instead of 120 states per bond the values change by less than 0.01. The strong pulse thus creates more entanglement in total, although less of it is found between two distant dimers.

\section{All pulses at the \texorpdfstring{\NoCaseChange{\bcvo}}{BaCu2V2O8} coupling}

Table~\ref{tab:pulses} lists the twelve pulses of Fig.~2(a), all at $\lambda=-0.2925$. Values are taken after the end of the pulse, up to 14 time units later. Pulses with $\tau\le20$ follow one curve in $n$. The pulse with $\tau=40$ seems to deviate: at three dimers it gives 0.06, against 0.19 to 0.21 for shorter pulses of similar density.

Longer runs explain most of this difference (Table~\ref{tab:long}). A pair front needs about $r/|\lambda|$ time units to separate by $r$ dimers. The first pairs of a pulse with $\tau=40$ therefore pass three dimers while the pulse is still on, and a value taken after the pulse misses them. Over the whole run the highest value at three dimers is 0.16, reached at $t=23$. It is still below the 0.21 of the short pulse with $A=0.06$, whose density is similar (0.028 against 0.026), because the pairs start at different times and do not arrive together. At seven to ten dimers this spread matters less, and the two pulses agree to within 0.013.

Table~\ref{tab:long} also gives the values of Fig.~1(d). They are the highest entanglement up to $t=50$ after the start of the pulse. Up to nine dimers the maximum is reached at $t\le45$ for every pulse with $A\le0.10$. At ten dimers it lies at the end of the window, so these values are lower limits. For $A=0.10$, 200 instead of 120 states per bond change $E$ by at most 0.002 at all distances up to ten and $t\le40$. A parabola through the three points around each maximum gives the best density. The product $r\,n$ at the maximum is 0.23, 0.23, 0.24, 0.25, 0.25, 0.27, 0.28 and 0.28 for $r=2$ to 9. The simple law predicts 0.15.

\begin{table}[h]
\caption{\label{tab:pulses}Density and highest entanglement after the pulse.}
\begin{ruledtabular}
\begin{tabular}{ccccc}
$\tau$ & $A$ & $n$ & $E(3)$ & $E(4)$\\
\hline
5 & 0.10 & 0.023 & 0.19 & 0.16\\
5 & 0.20 & 0.070 & 0.27 & 0.20\\
5 & 0.40 & 0.234 & 0.05 & 0.00\\
10 & 0.06 & 0.028 & 0.21 & 0.18\\
10 & 0.10 & 0.065 & 0.26 & 0.21\\
10 & 0.15 & 0.130 & 0.23 & 0.13\\
10 & 0.20 & 0.209 & 0.09 & 0.02\\
10 & 0.30 & 0.373 & 0.00 & 0.00\\
20 & 0.03 & 0.018 & 0.15 & 0.14\\
20 & 0.05 & 0.037 & 0.22 & 0.19\\
20 & 0.08 & 0.080 & 0.25 & 0.19\\
40 & 0.03 & 0.026 & 0.06 & 0.06\\
\end{tabular}
\end{ruledtabular}
\end{table}

\begin{table}[h]
\caption{\label{tab:long}Highest entanglement $E(r)$ over the whole run: up to $t=50$ after the start of the pulse for $\tau=10$, and up to $t=60$ for $\tau=40$. The best pulse with $\tau=10$ at each distance is in bold.}
\begin{ruledtabular}
\begin{tabular}{cccccccccccc}
$\tau$ & $A$ & $n$ & $r=2$ & 3 & 4 & 5 & 6 & 7 & 8 & 9 & 10\\
\hline
10 & 0.03 & 0.012 & 0.138 & 0.113 & 0.101 & 0.087 & 0.080 & 0.079 & 0.072 & 0.064 & 0.063\\
10 & 0.04 & 0.017 & 0.176 & 0.149 & 0.132 & 0.112 & 0.104 & 0.101 & 0.092 & 0.081 & 0.080\\
10 & 0.06 & 0.028 & 0.240 & 0.206 & 0.178 & 0.148 & 0.134 & 0.128 & \textbf{0.113} & \textbf{0.095} & \textbf{0.092}\\
10 & 0.08 & 0.045 & 0.288 & 0.244 & 0.204 & \textbf{0.163} & \textbf{0.139} & \textbf{0.130} & 0.108 & 0.082 & 0.076\\
10 & 0.10 & 0.065 & 0.321 & \textbf{0.263} & \textbf{0.208} & 0.156 & 0.121 & 0.106 & 0.077 & 0.044 & 0.032\\
10 & 0.12 & 0.088 & 0.340 & 0.263 & 0.191 & 0.127 & 0.078 & 0.057 & 0.020 & 0.005 & 0.004\\
10 & 0.15 & 0.130 & \textbf{0.342} & 0.229 & 0.128 & 0.043 & 0.009 & 0.007 & 0.004 & 0.000 & 0.000\\
10 & 0.20 & 0.208 & 0.284 & 0.088 & 0.020 & 0.003 & 0.000 & 0.000 & 0.000 & 0.000 & 0.000\\
10 & 0.30 & 0.373 & 0.120 & 0.002 & 0.000 & 0.000 & 0.000 & 0.000 & 0.000 & 0.000 & 0.000\\
40 & 0.03 & 0.026 & 0.162 & 0.158 & 0.141 & 0.133 & 0.127 & 0.116 & 0.102 & 0.100 & 0.096\\
\end{tabular}
\end{ruledtabular}
\end{table}

\section{Loss of pairs at four couplings}

For the runs of Figs.~2(b) and 2(c), the pulse length and the time after the pulse scale as $1/|\lambda|$ and the strength as $|\lambda|$, so that all runs cover the same distance. At $|\lambda|=0.2925$ the pulse has $\tau=10$ and $A=0.06$, 0.10, 0.15, followed by 16 time units. We subtract the pair amplitude of a run without a pulse and define the pair weight $W=\sum_{r=1}^{14}|\sum_ac_a(r)|^2$. $W$ oscillates weakly at frequency 2. For the slopes we average over 3 time units ($|\lambda|=0.2925$) or 9 ($|\lambda|=0.1$) and fit $\ln W=-\kappa\,n|\lambda|t$ through the origin. The theory uses the same $n$, and for $p(k)$ the normalized $|\sum_rc(r)\cos kr|^2$ at the end of the pulse. Table~\ref{tab:slopes} gives the results.

\begin{table}[h]
\caption{\label{tab:slopes}Loss constant $\kappa$ from iTEBD and from two-triplon scattering.}
\begin{ruledtabular}
\begin{tabular}{ccc}
$\lambda$ & iTEBD & Scattering theory\\
\hline
$-0.2925$ & 1.54 & 1.70\\
$+0.2925$ & 1.96 & 2.02\\
$-0.1$ & 1.71 & 1.72\\
$+0.1$ & 1.90 & 1.84\\
All & 1.80 & 1.83\\
\end{tabular}
\end{ruledtabular}
\end{table}

The averaged surviving weight agrees with the theory to 0.026 (rms), with a largest difference of 0.06. To test how sensitive the data are to the interaction, we compared three choices of the forward amplitude $F$. The rms error of $\ln W$, without averaging, is 0.054 for the exact scattering, 0.069 for $F=0$ (every collision destroys the pair amplitude) and 0.096 for $F=-1/3$ (pure hard-core reflection).

\section{Temperature}

We simulate a ring of 10 dimers exactly with $\lambda=-0.2925$ and $\tau=10$. Before the weak bonds are switched on, each dimer holds a triplon of random flavor with probability $n_{\rm th}$. We group the initial states by the number $N$ of thermal triplons and weight each group by its binomial probability, so one set of runs gives all temperatures. $N=0$ and 1 need one run each, $N=2$ is summed over all distances (10 runs), and $N=3$, 4 and 5 are sampled with 24, 24 and 16 random configurations. States with $N>5$ are given the average of $N=5$. All density matrices are averaged over translations and projected on their spin-rotation-invariant part.

Without thermal triplons, the ring agrees with the infinite chain up to 8 time units after the pulse to within 0.001, 0.007 and 0.019 at one, two and three dimers. We therefore stop at that time and at three dimers. The thermal state is that of isolated dimers. The bandwidth would raise $n_{\rm th}$ by the factor $I_0(|J'|/2T)$, with $I_0$ the modified Bessel function, which is 1.12 at 100~K. This equals a shift of 2 to 3~K.

\section{Phonons}

Lattice vibrations are modeled as independent white noise on each strong bond, $J\to J+\xi_d(t)$ with $\langle\xi_d(t)\xi_{d'}(t')\rangle=\gamma\hbar\,\delta_{dd'}\delta(t-t')$. Averaged over the noise, this is a Lindblad equation with jump operators $\sqrt{\gamma/\hbar}\,n_d$, where $n_d$ is the triplon number of dimer $d$. A single-triplon coherence decays at $\gamma/2\hbar$ and the pair amplitude at $\gamma/\hbar$. We average over 20 noise histories for each $\gamma$. Phonons that create or remove triplon pairs, and heating of the lattice by the pulse, are not included.

\section{Simulated x-ray signal}
\label{sec:xraysim}

The signal $S(q,t)$ is computed from iTEBD every 0.2 time units (3.2~fs), for distances up to 10. We convolve it with a Gaussian of the stated full width at half maximum $w$ and add noise of 1\% of the unpumped signal scale to each of nine momenta between 0 and $\pi/d$. The analysis uses only these data and the known $w$. A cosine transform gives $G_r(t)$. In a sliding window of $\pm2.2$ time units, $G_r$ is fitted by a linear background plus an oscillation at frequency $2J/\hbar$. The amplitude is divided by $2\exp[-(2Jw/2.355\hbar)^2/2]$ to give $|c(r)|$. Table~\ref{tab:xray} compares the result with the true value.

\begin{table}[h]
\caption{\label{tab:xray}Entanglement read from the signal at 20~fs resolution (mean of 60 noise trials) and true value, for each distance.}
\begin{ruledtabular}
\begin{tabular}{ccccccc}
 & \multicolumn{2}{c}{$A=0.06$} & \multicolumn{2}{c}{$A=0.10$} & \multicolumn{2}{c}{$A=0.20$}\\
$r$ & read & true & read & true & read & true\\
\hline
1 & 0.21 & 0.34 & 0.27 & 0.42 & 0.13 & 0.49\\
2 & 0.16 & 0.20 & 0.19 & 0.26 & 0.00 & 0.20\\
3 & 0.15 & 0.18 & 0.16 & 0.22 & 0.00 & 0.05\\
4 & 0.12 & 0.14 & 0.11 & 0.15 & 0.00 & 0.01\\
5 & 0.07 & 0.07 & 0.03 & 0.05 & 0.00 & 0.00\\
\end{tabular}
\end{ruledtabular}
\end{table}

The simulation assumes that the x-ray intensity follows the spin structure factor. Polarization, scattering geometry and lattice background are not included, and temperature and phonons are set to zero.

\bibliography{references}